\documentclass[11pt,a4paper]{article}

\usepackage[utf8]{inputenc}
\usepackage[T1]{fontenc}
\usepackage{amsmath,amssymb,amsthm,mathtools}
\usepackage{enumitem}
\usepackage{bm}
\usepackage{times}
\usepackage{microtype}
\usepackage{fullpage}
\usepackage{booktabs}
\usepackage{authblk}
\usepackage{xcolor}
\usepackage[font=small,labelfont=bf]{caption}
\usepackage{natbib}
\usepackage[colorlinks=true,backref=page]{hyperref}
\definecolor{darkblue}{rgb}{0.10,0.10,0.9}
\hypersetup{
linkcolor={darkblue},
citecolor={darkblue},
urlcolor={darkblue}
}
\newtheorem{theorem}{Theorem}[section]
\newtheorem{proposition}[theorem]{Proposition}
\newtheorem{lemma}[theorem]{Lemma}
\newtheorem{corollary}[theorem]{Corollary}
\theoremstyle{definition}
\newtheorem{definition}[theorem]{Definition}
\newtheorem{assumption}[theorem]{Assumption}
\theoremstyle{plain}
\newtheorem{remark}[theorem]{Remark}
\numberwithin{equation}{section}
\newcommand{\av}[1]{\langle{#1}\rangle}
\newcommand{\er}{\mathbb R}
\newcommand{\EE}{\mathbb E}
\newcommand{\Dd}{\mathcal D}
\newcommand{\tf}{\theta}
\newcommand{\rr}{\rho_{\mathrm{ref}}}
\newcommand{\Sref}{S_{\mathrm{ref}}}
\newcommand{\Tref}{T_{\mathrm{ref}}}
\newcommand{\Thref}{\Theta_{\mathrm{ref}}}

\newcommand{\Pref}{P_{\mathrm{ref}}}
\newcommand{\xx}{{\underline{x}}}
\newcommand{\bv}{{\underline{v}}}
\newcommand{\tke}{k}
\newcommand{\pdissip}{\varepsilon}
\newcommand{\ustar}{u_{\star}}
\newcommand{\Aop}{\mathcal A}
\newcommand{\ctwovar}{C_{2}^{\mathrm{Var}}}
\newcommand{\Dt}[1]{\frac{\bar{D}{#1}}{\bar{D}t}}
\newcommand{\gradx}{\nabla_{\xx}}
\newcommand{\divx}{\nabla_{\xx}\cdot}
\newcommand{\lapx}{\Delta_{\xx}}
\newcommand{\uv}{\vec u}
\newcommand{\up}{\vec u\,'}
\newcommand{\smallbullet}{\raisebox{+0.1ex}{\scalebox{0.7}{$\bullet$}}}
\title{Lagrangian stochastic model for saline density currents\\[0.4cm]
{\Large{Working notes on Fokker--Planck derivation of the second-moment equations\\ and identification with second-moment turbulent closures}} }
\author[1]{Mireille Bossy\footnote{mireille.bossy@inria.fr}}
\author[1]{Christophe Henry\footnote{christophe.henry@inria.fr}}
\author[2]{Kerlyns Martínez\footnote{kermartinez@udec.cl}}
\author[3]{H{\'e}ctor Olivero\footnote{hector.olivero@uv.cl}}
\affil[1]{Universit{\'e} C{\^o}te d'Azur, Inria, CNRS, France}
\affil[2]{Universidad de Concepci{\'o}n. Chile}
\affil[3]{ \textsc{cimfav-ingemat}, Universidad de Valpara{\'i}so. Chile}
\date{December 8, 2026}
\begin{document}
\maketitle
\begin{abstract}
We consider a Lagrangian stochastic model for turbulent density currents in the Boussinesq approximation and at high Reynolds number, in which each fluid particle carries its position, its velocity and its excess fractional density. In the case of interest, the latter is induced by salinity; temperature and atmospheric potential temperature are recovered through an affine change of variables. The velocity obeys a generalized Langevin equation combining Rotta's return to isotropy,
the isotropization-of-production closure and a buoyancy force with partial isotropization, and the scalar obeys a stochastic relaxation equation with mean-gradient production. Assuming that the particle system admits a smooth probability density, we derive formally from its Fokker--Planck equation the equations satisfied by the first-order moments, which coincide with the Reynolds-averaged Navier--Stokes equations in the Boussinesq approximation up to molecular transport. We then derive the stochastic differential equations of the fluctuating processes along particle trajectories and, from them, the transport equations of the Reynolds stresses, of the turbulent scalar flux and of the scalar variance. These computations show that, for a specific choice of the diffusion coefficients, the second-moment equations implied by the model take the form of the second-moment closure of \citet{shin2024lagrangian}, built on \citet{das-durbin-05}, with turbulent transport given by moments of the particle system and without pressure transport. Existence and uniqueness of solutions of the stochastic system are not addressed; we only discuss the necessary conditions under which it is defined.
\end{abstract}

\clearpage
\tableofcontents
\section{Introduction}\label{sec:intro}

Gravity, or density, currents are flows driven by horizontal density
differences under the action of gravity. They occur as saline
intrusions and dense overflows in the ocean, as outflows and sea
breezes in the atmosphere, and as turbidity currents on continental
slopes, and they have been extensively studied in the laboratory
\citep{ellison-turner-59,simpson82,simpson97}. When the density excess
is due to dissolved salt or to a temperature difference, the scalar is
\emph{active}: it acts on the momentum through buoyancy, and buoyancy
in turn produces or destroys the turbulence that controls mixing and
entrainment.

Numerical models of density currents usually solve the Reynolds-averaged Navier--Stokes (RANS) equations in the Boussinesq approximation, in which the Reynolds stresses and the turbulent scalar fluxes must be closed. Eddy-viscosity and eddy-diffusivity closures are used, for instance, in hydrostatic and non-hydrostatic simulations of currents on slopes \citep{PORCILE2022103085}, in three-dimensional simulations of non-confined saline currents \citep{Perez-Diaz_all_2019} compared with PIV--PLIF measurements \citep{Perez-Diaz_all_2018}, and in simulations of turbidity currents \citep{huang2007numerical,ElGawad2011}; see also \citet{Choi01122001}. Second-moment closures (SMC), in which transport equations are solved for the Reynolds stresses, the scalar fluxes and the scalar variance, account more faithfully for the anisotropy induced by stratification \citep{launder75,gibson-launder-78}.\medskip

{\bf Lagrangian stochastic models (LSM)}, also called probability density function (PDF) methods, describe the flow through stochastic fluid--particles carrying instantaneous quantities \citep{pope85,haworth-pope-86,thomson87,Pope_2000}. The one-point statistics of the particles are governed by a Fokker--Planck partial differential equation (PDE), from which the moment equations implied by an LSM follow exactly. This yields a direct correspondence between the coefficients of an LSM and those of an SMC \citep{pope94}, and the moments produced by an LSM are realizable by construction \citep{durbin-speziale-94}. 

Buoyancy has been included in LSMs for inhomogeneous and stratified flows
\citep{heinz,das-durbin-05,shin2024lagrangian}; in particular, \citet{shin2024lagrangian} adopt the LSM of \citet{das-durbin-05} reproducing SMC for the stratified atmospheric boundary layer and can be useful in some applications. 
For instance, the Stochastic Downscaling Method (SDM) \citep{BeBoChDrRoSa-09,BOSSY-2022} applies the Lagrangian
approach to geophysical boundary layers, the mean fields being computed from the particles themselves; the
particle approximation of the conditional expectations and its rate of convergence are analysed in
\citet{BoDuDrViBr-18}.

\paragraph{The purpose of these notes}is to formulate step by step an LSM for saline density currents and to derive, from its Fokker--Planck equation, the second-moment equations it implies, in order to compare them with the
SMC in the literature (see e.g.~\citet{shin2024lagrangian}). 
\medskip

\paragraph{The document is organized as follows.} 
Section~\ref{sec:physics} introduces the physical quantities, including excess fractional density associated with salinity and potential temperature, the Boussinesq approximation and its associated
Reynolds-averaged form. 
Then, in Section~\ref{sec:model} we state the LSM, its Fokker--Planck equation and the resulting first-order moment equations. 
Section~\ref{sec:second} derives the equations of the fluctuating processes along trajectories and the second-moment
equations that are later compared with SMC of \citet{shin2024lagrangian} in  Section~\ref{sec:closure}. Some final comments are included in  Section~\ref{sec:conclusion}, and bottom boundary conditions are summarized in Appendix~\ref{app:wall}.

\subsection*{Notation}
\noindent $\smallbullet$ Cartesian coordinates are
$\xx=(x^{(1)},x^{(2)},x^{(3)})=(x,y,z)$, with $z$ pointing upward, and
$e_z$ denotes the upward unit vector.

\noindent $\smallbullet$ The gravity vector is $\vec g=(g_1,g_2,g_3)=(0,0,-g)$, with $g>0$.

\noindent $\smallbullet$ Velocities are denoted $\uv=(u^{(1)},u^{(2)},u^{(3)})=(u,v,w)$, and $\vec a\cdot\vec b$ is the Euclidean inner product.

\noindent $\smallbullet$ $\delta_{ij}$ denotes the Kronecker symbol.

\noindent $\smallbullet$ For a scalar field $\varphi$, $\gradx\varphi$ is
its gradient, $\partial_i\varphi=\partial\varphi/\partial x^{(i)}$ and
$\lapx\varphi$ its Laplacian; for a vector field $\vec F$, $\divx\vec F$
is its divergence. 

\noindent $\smallbullet$ For a function $h(\xx,\bv,\dots)$ of position and velocity,
$\nabla_{\bv}h$ and $\nabla_{\bv}\cdot$ denote the gradient and divergence with respect to $\bv$.

\noindent $\smallbullet$ For a vector field $\vec a$, the vector
$(\vec a\cdot\gradx)\uv$ has components $\vec a\cdot\gradx u^{(i)}$.

\noindent $\smallbullet$ Means are denoted $\av{\cdot}$ and
fluctuations by a prime (see \S~\ref{sec:RANS}).

\noindent $\smallbullet$ The mean material derivative of $A$ is defined by
\[
\Dt{A}=\partial_t A +\av{\uv}\cdot\gradx A.
\]

\noindent $\det M$ is the determinant of a square matrix $M$.

\section{Stratified flows in the Boussinesq approximation and their statistical description}\label{sec:physics}

\subsection{Physical quantities and conservation laws}

We consider seawater occupying a domain $\Dd\subset\er^3$ and described,
at the continuum level, by the following fields of $(t,\xx)\in \er^+\times\Dd$: 
\begin{itemize}[label=\smallbullet, itemsep=0pt, topsep=4pt]
\item the \emph{density} $\rho$ (mass per unit volume, in kg\,m$^{-3}$), 
\item the \emph{velocity} $\vec U$ (in m\,s$^{-1}$), 
\item the \emph{pressure} $P$ (in Pa), representing the normal force per unit area exerted by the surrounding fluid, 
\item the \emph{temperature} $T$ (in K), 
\item the \emph{absolute salinity} $S$ (in g/kg), defined as the mass of dissolved salt per unit mass of seawater. 
\end{itemize}
The density should then be read as $\rho=\rho(S,T,P)$; for the depths considered in laboratory and coastal flows, its dependence on pressure is negligible and we write $\rho=\rho(S,T)$.

\medskip
Around a reference state $(\Sref,\Tref)$ of density $\rr\coloneqq\rho(\Sref,\Tref)$, a first-order Taylor expansion of the equation of state gives
\begin{equation}\label{eq:eos}
\begin{aligned}
& \frac{\rho-\rr}{\rr}=\beta\,(S-\Sref)-\alpha\,(T-\Tref),\\
\text{with} \quad &\beta=\frac{1}{\rr}\frac{\partial\rho}{\partial S}(\Sref,\Tref),\qquad 
\alpha=-\frac{1}{\rr}\frac{\partial\rho}{\partial T}(\Sref,\Tref).
\end{aligned}
\end{equation}
The \emph{haline contraction coefficient} $\beta>0$ measures the relative
increase of density per unit of added salt; for seawater the standard value is
$\beta\simeq0.78\times10^{-3}\,(\mathrm{g/kg})^{-1}$ \citep{feistel2010thermophysical}. \\
The
\emph{thermal expansion coefficient} $\alpha$ on the other hand measures the relative
decrease of density per unit increase of temperature; it depends
strongly on $\Tref$. For standard seawater (with a salinity of 35 g/kg at atmospheric pressure), it is ranging from approximately \(0.5 \times 10^{-4} \text{ K}^{-1}\) at 0°C to \(3.0 \times 10^{-4} \text{ K}^{-1}\) at 25°C. For temperate open-ocean surface conditions (around 15°C to 20°C), a representative baseline value of \(2.0 \times 10^{-4} \text{ K}^{-1}\) to \(2.5 \times 10^{-4} \text{ K}^{-1}\) is commonly adopted. Additionally, this coefficient increases substantially with depth. Precise localized estimations are typically computed using the international TEOS-10 framework \citep{teos10}.
\medskip

The motion of the fluid is governed by the standard conservation laws: the
\emph{conservation of mass} and the \emph{conservation of momentum}, stating that the rate of
change of its momentum equals the sum of the forces acting on it (pressure, weight, and viscous stresses), which for water
are those of a Newtonian fluid of constant dynamic viscosity $\mu$ with vanishing bulk viscosity. Additionally, we consider the
\emph{conservation of salt}, stating that salt is transported by the
velocity and spreads by molecular diffusion, with a diffusive flux
proportional to the salinity gradient (Fick's law) and molecular
diffusivity $\kappa$. In differential form, these laws are the
compressible Navier--Stokes equations coupled with a salt transport
equation,
\begin{equation}\label{eq:NS}
\begin{aligned}
&\partial_t\rho+\divx(\rho\vec U)=0,\\
&\rho\big(\partial_t\vec U+(\vec U\cdot\gradx)\vec U\big)=-\gradx P+\rho\,\vec g
+\mu\Big(\lapx\vec U+\tfrac13\gradx(\divx\vec U)\Big),\\
&\rho\big(\partial_tS+\vec U\cdot\gradx S\big)=\divx\big(\rho\,\kappa \gradx S\big).
\end{aligned}
\end{equation}
Temperature obeys a similar heat equation, with thermal diffusivity in
place of $\kappa$, when viscous heating is neglected.

A fluid at rest with uniform salinity $\Sref$ and temperature $\Tref$ has
uniform density $\rr$, and its pressure $\Pref$ satisfies the
\emph{hydrostatic balance} $\gradx \Pref=\rr\vec g$, that is, the pressure
force balances the weight; hence $\Pref(z)=P_0-\rr g z$, where $P_0=\Pref(0)$ is the pressure at the level $z=0$. 
We write $P=\Pref+p$, where $p$ is the \emph{pressure
deviation} from hydrostatic equilibrium. Since $\gradx \Pref=\rr\vec g$,
the momentum equation becomes
\begin{equation}\label{eq:NS_dev}
\rho\big(\partial_t\vec U+(\vec U\cdot\gradx)\vec U\big)=-\gradx p+(\rho-\rr)\,\vec g
+\mu\Big(\lapx\vec U+\tfrac13\gradx(\divx\vec U)\Big),
\end{equation}
in which only the density difference with the reference state
contributes to the gravitational force.

\subsection{Excess fractional density and the Boussinesq approximation}

\begin{definition}\label{def:theta}
At constant temperature $T=\Tref$, we define the \emph{excess fractional density}
associated with salinity as the relative density difference with the
reference state,
\begin{equation}\label{eq:theta_def}
\tf:=\frac{\rho-\rr}{\rr}=\beta\,(S-\Sref),
\end{equation}
where the last equality is due to Eq. \eqref{eq:eos}.
\end{definition}

For salinity differences of a few g per kg, $|\tf|$ is of order $10^{-3}$.
The \emph{Boussinesq approximation} \citep{boussinesq1903,spiegel-veronis-60}
exploits $|\tf|\ll1$ and replaces the density by $\rr$ wherever it
multiplies an acceleration of the flow. However, the term $(\rho-\rr)\vec g=\rr\tf\vec g$
is retained, because the gravitational acceleration is large compared
with the accelerations of the flow, so that the \emph{reduced gravity}
$g\tf$ is comparable to them.

Since $\tf$ is an affine function of $S$, salt conservation gives, at leading order in $\tf$,
$\partial_t\tf+\vec U\cdot\gradx\tf=\kappa\,\lapx\tf$, while mass conservation, written with
$\rho=\rr(1+\tf)$, reads
\[(1+\tf)\,\divx\vec U=-(\partial_t\tf+\vec U\cdot\gradx\tf)=-\kappa\,\lapx\tf .\]
If $L$, $U$ and $\Delta\tf$ denote typical length, velocity and density-anomaly scales, the ratio of
$|\divx\vec U|$ to a typical velocity gradient $U/L$ is of order $\Delta\tf\,\kappa/(UL)=\Delta\tf/\mathrm{Pe}$,
where $\mathrm{Pe}=UL/\kappa$ is the P\'eclet number. Both factors are small ($|\tf|\ll1$ and,
with $\kappa\approx10^{-9}$\,m$^2$\,s$^{-1}$, $\mathrm{Pe}\gg1$), so mass conservation reduces to $\divx\vec U=0$.
In the momentum equation~\eqref{eq:NS_dev}, the term $\tfrac13\gradx(\divx\vec U)$ then vanishes, and
the Boussinesq approximation consists in replacing $\rho$ by $\rr$ everywhere except in the buoyancy term
$(\rho-\rr)\vec g=\rr\tf\,\vec g$, the relative error being of order $|\tf|$.
Denoting by $\uv$ the velocity field in this approximation, we obtain the \emph{incompressible
Navier--Stokes equations in the Boussinesq approximation}.

Hence, denoting by $\vec u$ the velocity field in
this approximation, we obtain the \emph{incompressible Navier--Stokes
equations in the Boussinesq approximation}
\begin{equation}\label{eq:boussinesq}
\begin{aligned}
& \divx\uv=0,\\
& \partial_t\uv+(\uv\cdot\gradx)\uv=-\frac{1}{\rr}\gradx p+\tf\,\vec g+\nu\lapx\uv,\\
&\partial_t\tf+\uv\cdot\gradx\tf=\kappa\, \lapx\tf,
\end{aligned}
\end{equation}
where $\nu=\mu/\rr$ is the \emph{kinematic viscosity} (about
$10^{-6}$\,m$^2$\,s$^{-1}$ for water) and $\kappa$ is of order
$10^{-9}$\,m$^2$\,s$^{-1}$. The buoyancy force per unit mass
$\tf\,\vec g=-g\,\tf\,e_z$ accelerates downward the fluid parcels that are
saltier than the reference ($\tf>0$) and upward those that are fresher.

\subsection{Temperature and potential temperature}\label{sec:theta_temperature}

System \eqref{eq:boussinesq} also describes thermally stratified flows
after an affine change of the scalar variable.

\paragraph{Temperature in water.} At constant salinity, the excess fractional density $\tf$ in \eqref{eq:theta_def} of Definition \ref{def:theta} is modified according to \eqref{eq:eos}, and gives 
\begin{align}\label{eq:theta_temp_water}
\tf=-\alpha\,(T-\Tref),
\end{align}
and \eqref{eq:boussinesq} holds with $\kappa$ the thermal diffusivity.

\paragraph{Potential temperature in the atmosphere.} In the atmosphere,
pressure varies significantly with altitude and the relevant
thermodynamic variable is the \emph{potential temperature} $\Theta$,
defined as the temperature that an air parcel would reach if brought
adiabatically (without heat exchange) to a reference pressure; it is
conserved by a dry air parcel in adiabatic motion. In the Boussinesq
approximation for a dry atmosphere, 
the buoyancy force per unit mass is
$g\,(\Theta-\Thref)/\Thref\,e_z$, where $\Thref$ is a constant reference
potential temperature \citep[Sect.~2.5]{vallis2006}. 
Setting then
\begin{equation}\label{eq:theta_Theta}
\tf:=-\frac{\Theta-\Thref}{\Thref},
\end{equation}
the buoyancy force reads $\tf\,\vec g$, and \eqref{eq:boussinesq} holds with $\kappa$ the thermal diffusivity of air.
Definition~\eqref{eq:theta_Theta} is consistent with~\eqref{eq:theta_def}: for an ideal gas, $\rho\propto1/\Theta$ at a given pressure,
so that $(\rho-\rr)/\rr=\Thref/\Theta-1\simeq-(\Theta-\Thref)/\Thref$ to first order; warmer air ($\tf<0$) is thus lifted, as  water fresher than the reference in the saline case. 

The reference value $\Thref$ is taken constant, representative of near-surface conditions and chosen once
for each flow: typically $\Thref\approx300$\,K for a convective boundary layer, and $\Thref=265$\,K for the
stable boundary layer of the GABLS1 intercomparison, whose initial potential temperature is uniform at this
value in the lowest $100$\,m \citep{beare2006}. Since potential temperature differences in the atmospheric
boundary layer are of a few kelvin, $|\tf|$ is then of order $10^{-2}$, and the buoyancy parameter $g/\Thref$
is about $0.03$\,m\,s$^{-2}$\,K$^{-1}$.

\begin{remark}\label{rem:theta0}
In \citet{shin2024lagrangian}, the buoyancy is written with a basic-state potential temperature $\theta_0(z)$
(and density $\rho_0(z)$) depending on height, rather than with a constant $\Thref$. Since $\theta_0$ is
deterministic, definition~\eqref{eq:theta_Theta} with $\Thref$ replaced by $\theta_0(z)$ remains affine in $\Theta$
at each height, so that fluctuations, fluxes and variances are related in the same way; only vertical
derivatives of the mean acquire an additional term proportional to $\theta_0'(z)$. Over the depth of the
atmospheric boundary layer, $\theta_0$ varies by a few per cent at most, so that taking it constant, as done in these working notes, does not affect the discussion in Section~\ref{sec:closure}.
\end{remark}

\subsection{Reynolds-averaged Navier--Stokes equations}\label{sec:RANS}

In what follows, $\tf$ therefore stands indifferently for the salinity-induced density excess or for the
rescaled potential temperature~\eqref{eq:theta_Theta}, both being governed by~\eqref{eq:boussinesq}.
We now turn to the statistical description of these flows.
\medskip

In a turbulent flow, the solution of \eqref{eq:boussinesq} varies over
a wide range of scales and is sensitive to perturbations of the initial
and boundary data, so that it is described statistically. The fields
$\uv$, $p$ and $\tf$ are regarded as random fields, $\av{\cdot}$ denotes
the ensemble average (the expectation in the sense of \eqref{eq:mean_def}), and each field is split into
its mean and its fluctuation (\emph{Reynolds decomposition}):
\[
\uv=\av{\uv}+\up,\qquad p=\av p+p',\qquad \tf=\av\tf+\tf',\qquad\text{with }\ 
\av{\up}=0,\ \av{p'}=0,\ \av{\tf'}=0.
\]

In the case of potential temperature, since \eqref{eq:theta_Theta} is affine, means and fluctuations
transform as
\begin{equation}\label{eq:map_moments}
\av{\tf}=-\frac{\av\Theta-\Thref}{\Thref},\qquad
\tf'=-\frac{\Theta'}{\Thref},\qquad
\av{u'^{(i)}\tf'}=-\frac{\av{u'^{(i)}\Theta'}}{\Thref},\qquad
\av{\tf'^2}=\frac{\av{\Theta'^2}}{\Thref^2}.
\end{equation}
so that all the results below, stated for $\tf$, transfer to potential temperature through these identities;
this is used in Section~\ref{sec:closure} to compare with closures written in terms of $\Theta$.
\medskip

Averaging \eqref{eq:boussinesq} and using $\divx\up=0$ yields the
\emph{Reynolds-averaged Navier--Stokes (RANS) equations in the
Boussinesq approximation}: for $i=1,2,3$,
\begin{equation}\label{eq:RANS}
\begin{aligned}
&\divx\av{\uv}=0,\\
&\Dt{\av{u^{(i)}}}=-\frac1\rr\partial_i\av p+g_i\av\tf-\divx\av{u'^{(i)}\up}+\nu\lapx\av{u^{(i)}},\\
&\Dt{\av\tf}=-\divx\av{\tf'\up}+\kappa\, \lapx\av\tf.
\end{aligned}
\end{equation}
The nonlinear advection terms of \eqref{eq:boussinesq} give rise to 
\begin{itemize}[label=\smallbullet, itemsep=0pt, topsep=4pt]
\item the \emph{Reynolds stresses} $\av{u'^{(i)}u'^{(j)}}$, which represent the mean transport of momentum by the fluctuations, 
\item the \emph{turbulent scalar fluxes} $\av{\tf'\up}$. 
\end{itemize}
This gives rise to the so-called  \emph{closure problem} of
turbulence where second-order moments are not
determined by \eqref{eq:RANS}.

The fluctuations are further characterized by two pairs of quantities. For the velocity, the
\emph{turbulent kinetic energy} $\tke=\frac12\av{|\up|^2}$ and its rate of conversion into heat by viscosity,
the \emph{dissipation rate} $\pdissip$, defined for homogeneous turbulence by
$\pdissip=\nu\sum_{i}\av{|\gradx u'^{(i)}|^2}$. For the scalar, the half-variance $\frac12\av{\tf'^2}$ and
its dissipation rate by molecular diffusion, $\pdissip_\tf=\kappa\,\av{|\gradx\tf'|^2}$.

Exact transport equations for $\av{u'^{(i)}u'^{(j)}}$, $\av{u'^{(i)}\tf'}$ and $\av{\tf'^2}$ can be derived
from \eqref{eq:boussinesq}; they contain third-order moments, correlations involving the pressure
fluctuation $p'$, and dissipation terms, which must be modeled. A second-moment closure (SMC) supplies
such models term by term, from physical arguments and calibration. 
\medskip

A Lagrangian stochastic model proceeds the other way round: it prescribes the dynamics of fluid particles, and the moment equations follow from it. The next sections show that the LSM of Section~\ref{sec:model} implies a closed system of SMC type, which is compared in Section~\ref{sec:closure} with the closure of \citet{shin2024lagrangian}.

\section{The Lagrangian stochastic model and its first-order moments}\label{sec:model}

A Lagrangian stochastic
model describes the turbulent flow through a population of fluid particles, whose position, velocity and scalar evolve according to a system of stochastic differential equations; Eulerian means are then recovered as conditional expectations given the particle position. This approach goes back to the generalized Langevin model of \citet{haworth-pope-86} and to \citet{pope85,Pope_2000}; we use here a version that includes the scalar $\tf$ and its buoyancy effect, in the spirit of \citet{das-durbin-05} and \citet{shin2024lagrangian}. We state the model below, derive its Fokker--Planck equation, and deduce the equations satisfied by the first-order moments, which are compared with the RANS equations~\eqref{eq:RANS}.

\subsection{The stochastic differential system}

The state of a fluid particle at time $t$ is $(X_t,\uv_t,\tf_t)\in\Dd\times\er^3\times\er$. For a function $h(\uv,\tf)$, the associated Eulerian mean field is the conditional expectation
\begin{equation}\label{eq:mean_def}
\av{h}(t,\xx)=\EE\big[h(\uv_t,\tf_t)\,\big|\,X_t=\xx\big],
\end{equation}
and the fluctuations along trajectories are $\up_t=\uv_t-\av{\uv}(t,X_t)$ and $\tf'_t=\tf_t-\av\tf(t,X_t)$. All the second-order quantities of Section~\ref{sec:physics} are defined from \eqref{eq:mean_def}: $\tke=\frac12\av{|\up|^2}$, the production tensor and the buoyancy production tensor are
\begin{equation}\label{eq:production}
\begin{aligned}
\mathcal P_{ij}& =-\av{u'^{(i)}\up}\cdot\gradx\av{u^{(j)}}-\av{u'^{(j)}\up}\cdot\gradx\av{u^{(i)}},\\
\mathcal G_{ij}& =g_i\av{u'^{(j)}\tf'}+g_j\av{u'^{(i)}\tf'},
\end{aligned}
\end{equation}
and $\mathcal P=\frac12\sum_{i}\mathcal P_{ii}$,
$\mathcal G=\frac12\sum_{i}\mathcal G_{ii}=\vec g\cdot\av{\tf'\up}=-g\av{w'\tf'}$.

The quantity $\mathcal P$ is the rate at which the mean shear transfers energy to the fluctuations, and $\mathcal G$ is the rate at which buoyancy
does so. Stably stratified flows are characterized by $\mathcal G<0$. 

\begin{definition}[LSM]\label{def:LSM}
The \emph{Lagrangian stochastic model} (LSM) considered in this paper is
the system
\begin{subequations}\label{eq:SDE}
\begin{align}
dX_t={}&\uv_t\,dt,\label{eq:SDE_X}\\
d\uv_t={}&-\frac{1}{\rr}\gradx\av p(t,X_t)\,dt
-\frac{C_R}{2}\frac{\pdissip}{\tke}(t,X_t)\,\up_t\,dt
+C_2\,(\up_t\cdot\gradx)\av{\uv}(t,X_t)\,dt\nonumber\\
&+\big(\tf_t-C_5\,\tf'_t\big)\,\vec g\,dt
+\sqrt{C_0\pdissip(t,X_t)}\;dB_t,\label{eq:SDE_u}\\
d\tf_t={}&-\Big(c_{1\tf}-\frac{C_R}{2}\Big)\frac{\pdissip}{\tke}(t,X_t)\,\tf'_t\,dt
+c_{4\tf}\,\up_t\cdot\gradx\av\tf(t,X_t)\,dt\nonumber\\
&\quad+\kappa \ \lapx\av\tf(t,X_t)\,dt+\sqrt{c_\tf(t,X_t)}\;dW_t,\label{eq:SDE_theta}
\end{align}
\end{subequations}
where $B$ is a three-dimensional and $W$ a one-dimensional standard
Brownian motion, independent of each other and of the initial condition,
$\up_t=\uv_t-\av\uv(t,X_t)$ and $\tf'_t=\tf_t-\av\tf(t,X_t)$. The coefficients
$C_R$, $C_2$, $C_5$, $c_{1\tf}$ and $c_{4\tf}$ are constants, and the
diffusion coefficients $C_0$ and $c_\tf$ are fields specified in
Section~\ref{sec:closure}.
\end{definition}

\paragraph{High-Reynolds-number regime.} 
The LSM \eqref{eq:SDE} is designed for flows
at high Reynolds number $Re=UL/\nu$, where $U$ and $L$ are characteristic velocity and length scales of the mean flow. In this regime the
transport of mean momentum by molecular viscosity, $\nu\lapx\av{\uv}$, is
negligible compared with its transport by the velocity fluctuations,
$\divx\av{u'^{(i)}\up}$, except in thin viscous layers adjacent to walls. In
the turbulent-viscosity hypothesis \citep[Ch.~10]{Pope_2000}, where
$\av{u'^{(i)}u'^{(j)}}=\frac23\tke\delta_{ij}-\nu_T(\partial_j\av{u^{(i)}}+\partial_i\av{u^{(j)}})$,
with a turbulent viscosity $\nu_T(t,\xx)$, the ratio of the two
contributions is $\nu/\nu_T$, and $\nu_T\gg\nu$ away from walls. Viscosity nevertheless plays an essential role: it removes kinetic energy at the smallest scales of the flow at the rate $\pdissip$. According to Kolmogorov's similarity hypotheses
\citep[Ch.~6]{Pope_2000}, at high Reynolds number, $\pdissip$ does not depend on $\nu$, being set by the energy cascade from the large scales, and the statistics of the inertial range depend on $\pdissip$ only. For this reason, the LSM contains no viscous drift in \eqref{eq:SDE_u}, and
molecular viscosity enters only through $\pdissip$, in the relaxation
rate $\pdissip/\tke$ and in the noise intensity $C_0\pdissip$. 

The dissipation rate is not provided by the LSM; it is assumed to be a given positive
field, obtained for instance from a transport equation or from the
turbulent viscosity through $\pdissip=C_\mu\tke^2/\nu_T$, so that only the
turbulent viscosity is tracked. None of the results below depends on
this choice. 

\medskip
The same argument applies to the scalar, with the P\'eclet number $UL/\kappa$ in place of $Re$; since $\kappa \ll\nu$ for salt,
the molecular term $\kappa\lapx\av\tf$ in \eqref{eq:SDE_theta} is even
smaller. It is retained for consistency with \eqref{eq:boussinesq}, and
dropping it does not modify the second-moment equations of Section~\ref{sec:second}. 

\medskip
Near walls, the no-slip condition damps the velocity fluctuations and the local turbulence Reynolds number
$\tke^2/(\nu\pdissip)$ tends to zero, so that the high-Reynolds-number assumptions underlying the model fail
in a thin viscous layer; this layer is not resolved, and boundary conditions based on wall laws are used
instead (Appendix~\ref{app:wall}).

\paragraph{Term by term contribution in the LSM.} Since the coefficients of \eqref{eq:SDE} depend on the conditional law
of $(\uv_t,\tf_t)$ given $X_t$ through \eqref{eq:mean_def}, the LSM is a
nonlinear stochastic differential equation of McKean--Vlsov type \citep{BOSSY-2022}. The terms of
\eqref{eq:SDE} have the following interpretation:
\begin{itemize}
\item The mean pressure gradient is the only pressure contribution retained in the instantaneous dynamics. Here the field $\av p$
is the mean deviation from the hydrostatic reference pressure $\Pref$; in the Boussinesq approximation it is no
longer related to the density through an equation of state, and acts as a Lagrange multiplier enforcing
$\divx\av{\uv}=0$, which, by Proposition~\ref{prop:first_moments}, is equivalent to the conservation of a
uniform particle density.

\item The drift
  $-\frac{1}{2}C_R\frac\pdissip\tke\up_t+C_2(\up_t\cdot\gradx)\av\uv$ models the
  correlation between pressure fluctuations and velocity gradients. Its
  first part is Rotta's return to isotropy \citep{rotta51}, and its
  second part is the isotropization-of-production closure
  \citep{launder-reece-rodi-75}, in the Lagrangian form of
  \citet{haworth-pope-86,pope94}. The constant $C_2$ may be replaced by the variable coefficient
\begin{align}\label{eq:ctwovar}
\ctwovar=\min\left(1, C_{\nu} \dfrac{\det\big(\av{u'^{(i)}u'^{(j)}}\big)_{ij}}{(\frac23\tke)^3}\right)\, C_2
\end{align}
 of \cite{dreeben1998}, in some cases of near wall turbulence and to improve the model's performance in the logarithmic layer for some well chosen constant $C_\nu$. Such refinement could be done without modifying the derivations below.

\item The term $\tf_t\vec g$ is the instantaneous buoyancy force of
  \eqref{eq:boussinesq}. The term $-C_5\tf'_t\vec g$ models the part of
  the fluctuating buoyancy force counteracted by pressure fluctuations,
  that is, the isotropization of buoyancy production
  \citep{launder75,gibson-launder-78,das-durbin-05}. It leaves the mean
  buoyancy $\av\tf\vec g$ unchanged.
\item The Brownian term $\sqrt{C_0\pdissip}\,dB_t$ represents the effect of   the small scales,  consistently with Kolmogorov's inertial-range   similarity.
\item In \eqref{eq:SDE_theta}, the first term relaxes the scalar towards
  its local mean at a rate shifted by $C_R/2$; this shift compensates
  the Rotta relaxation of the velocity, so that the scalar flux relaxes
  at the rate $c_{1\tf}\pdissip/\tke$ (see Proposition~\ref{prop:flux}). The
  $c_{4\tf}$ term models the part of the pressure--scalar-gradient
  correlation proportional to the mean scalar gradient
  \citep{das-durbin-05}. Molecular diffusion acts on the mean through
  $\kappa\lapx\av\tf$, while the molecular smoothing of the
  fluctuations is represented by the relaxation and noise terms, the
  coefficient $c_\tf$ being calibrated on the scalar dissipation rate.
\end{itemize}

\begin{remark}[The LSM for potential temperature]\label{rem:LSM_Theta}
The LSM \eqref{eq:SDE} is written for the salinity-induced excess
$\tf$. Let the scalar instead represent potential temperature through
\eqref{eq:theta_Theta}, with $\Thref$ constant, and define the particle
potential temperature $\Theta_t:=\Thref(1-\tf_t)$, with mean
$\av\Theta=\Thref(1-\av\tf)$ and fluctuation $\Theta'_t=-\Thref\,\tf'_t$. Then
\eqref{eq:SDE} is equivalent to the system formed by \eqref{eq:SDE_X} and 
\begin{align}
d\uv_t={}&-\frac{1}{\rr}\gradx\av p\,dt
-\frac{C_R}{2}\frac{\pdissip}{\tke}\,\up_t\,dt
+C_2\,(\up_t\cdot\gradx)\av{\uv}\,dt\nonumber\\
&+\frac{g}{\Thref}\Big((\Theta_t-\Thref)-C_5\,\Theta'_t\Big)\,e_z\,dt
+\sqrt{C_0\pdissip}\;dB_t,\label{eq:SDE_u_Theta}\\
d\Theta_t={}&-\Big(c_{1\tf}-\frac{C_R}{2}\Big)\frac{\pdissip}{\tke}\,\Theta'_t\,dt
+c_{4\tf}\,\up_t\cdot\gradx\av\Theta\,dt
+\kappa\lapx\av\Theta\,dt+\sqrt{c_\Theta}\;d\widetilde W_t,\label{eq:SDE_Theta}
\end{align}
where all fields are evaluated at $(t,X_t)$, $\widetilde W=-W$ is a standard
Brownian motion, and $c_\Theta=\Thref^2c_\tf$. The change of variables
affects the LSM in two ways only.
\begin{itemize}
\item \emph{Buoyancy.} The force $(\tf_t-C_5\tf'_t)\vec g$ becomes
  $g\,\Thref^{-1}\big((\Theta_t-\Thref)-C_5\Theta'_t\big)e_z$: warmer particles
  ($\Theta_t>\Thref$) are accelerated upward, whereas saltier particles
  ($\tf_t>0$) are accelerated downward. Accordingly, the buoyancy
  production entering $C_0$ (see \eqref{eq:C0})  reads
  $\mathcal G=\vec g\cdot\av{\tf'\up}=g\,\Thref^{-1}\av{w'\Theta'}$.
\item \emph{Scalar equation.} Every drift term of \eqref{eq:SDE_theta} is
  linear in the fluctuation or in derivatives of the mean, so it keeps
  its form under the affine map \eqref{eq:theta_Theta}, with the same
  constants $c_{1\tf}$, $c_{4\tf}$ and $\kappa$. Only the diffusion
  coefficient is rescaled, by $\Thref^2$.
\end{itemize}
 
If the reference state depends on the
altitude, as for a basic-state profile $\Thref(z)$  (see Remark \ref{rem:theta0}), the map $\tf_t=1-\Theta_t/\Thref(X^{(3)}_t)$ depends on the particle position, and the chain rule along \eqref{eq:SDE_X} produces an additional drift proportional to $w_t\,d\Thref/dz$; this case is not considered here.
\end{remark}

\begin{remark}
For the temperature of water at constant salinity, $\tf=-\alpha(T-\Tref)$ is again affine with a constant
coefficient, so that the same conclusions hold with $\Thref^{-1}$ replaced by $\alpha$: the equation for $\tf$
is~\eqref{eq:SDE_theta}, with $\kappa$ now the thermal diffusivity. This assumes a linearized equation of state,
and a single active scalar; when salinity and temperature vary together, their different diffusivities would
require two scalar equations.
\end{remark}

\subsection{Fokker--Planck equation}

\begin{assumption}\label{ass:regularity} In what follows we assume:
\begin{enumerate}
    \item The LSM \eqref{eq:SDE} admits a solution such that, for every $t>0$,
$(X_t,\uv_t,\tf_t)$ has a density $f(t,\xx,\bv,a)$  on $\Dd\times\er^3\times\er$ absolutely continuous with respect to the Lebesgue measure, which is smooth and decays,
together with its derivatives, faster than any polynomial as
$|\bv|+|a|\to+\infty$, uniformly in $(t,\xx)$. \footnote{As we are not discussing here boundary conditions, this fast decay assumption is a mathematical artifact to ensure that very large values carry negligible probability and that every moment used in the derivations is finite.}
\item The mean fields entering the coefficients of
\eqref{eq:SDE} are smooth.
\item $C_0\geq0$ and $c_\tf\geq0$.\footnote{These conditions ensure that the diffusion coefficients are well-defined.}
\end{enumerate}

\end{assumption}

The derivations of this section and the next are carried out under Assumption~\ref{ass:regularity}; the existence of such solutions is discussed in Section~\ref{sec:defined}. We write the drifts of \eqref{eq:SDE_u} and \eqref{eq:SDE_theta} as functions of
$(t,\xx,\bv,a)\in \er^+\times\Dd\times\er^3\times\er$:
\begin{align}
\vec b(t,\xx,\bv,a)&=-\frac1\rr\gradx\av p-\frac{C_R}{2}\frac\pdissip\tke(\bv-\av\uv)+C_2\big((\bv-\av\uv)\cdot\gradx\big)\av\uv\nonumber\\
&\quad+\big(a-C_5(a-\av\tf)\big)\vec g,\\
b^{\tf}(t,\xx,\bv,a)&=-\Big(c_{1\tf}-\frac{C_R}2\Big)\frac\pdissip\tke(a-\av\tf)+c_{4\tf}(\bv-\av\uv)\cdot\gradx\av\tf+\kappa\lapx\av\tf,
\end{align}
where all mean fields and coefficients are evaluated at $(t,\xx)$. The
density $f$ solves the Fokker--Planck equation
\begin{equation}\label{eq:FP}
\partial_tf+\bv\cdot\gradx f
=-\nabla_{\bv}\cdot\big(\vec b\,f\big)-\partial_a\big(b^\tf f\big)
+\frac12C_0\pdissip\,\Delta_\bv f+\frac12c_\tf\,\partial^2_{aa}f,
\end{equation}
and the mean fields are given by
\begin{equation}\label{eq:mean_f}
\varrho(t,\xx)=\int_{\er^3\times\er}f(t,\xx,\bv,a)\,d\bv\,da,\qquad
\av{g}(t,\xx)=\frac{1}{\varrho(t,\xx)}\int_{\er^3\times\er}g(\bv,a)\,f(t,\xx,\bv,a)\,d\bv\,da,
\end{equation}
where $\varrho$ is the marginal density of the particle positions. Let
$\Aop$ be the infinitesimal generator of $(t,X_t,\uv_t,\tf_t)$, acting on smooth
functions $h(t,\xx,\bv,a)$ as
\begin{equation}\label{eq:generator}
\Aop h=\partial_th+\bv\cdot\gradx h+\vec b\cdot\nabla_\bv h+b^\tf\partial_ah
+\frac12C_0\pdissip\,\Delta_\bv h+\frac12c_\tf\,\partial^2_{aa}h .
\end{equation}

\begin{lemma}[Moment identity]\label{lem:weak}
Under Assumption~\ref{ass:regularity}, for every smooth function
$h(t,\xx,\bv,a)$ with polynomial growth in $(\bv,a)$,
\begin{equation}\label{eq:weak}
\partial_t\big(\varrho\av{h}\big)+\divx\big(\varrho\av{\uv\,h}\big)=\varrho\,\av{\Aop h},
\end{equation}
where $\av{h}(t,\xx)$ and $\av{\uv\,h}(t,\xx)$ are defined as in \eqref{eq:mean_f}.
\end{lemma}

\begin{proof} For any smooth function $h$ having polynomial growth, due to Assumption \ref{ass:regularity},  we notice that from the product rule and Leibniz rule:
\begin{align*}
&\int h(t,\xx,\bv,a)\,\partial_tf (t,\xx,\bv,a)\,d\bv\, d a\\
&\quad =\partial_t\int h(t,\xx,\bv,a)f(t,\xx,\bv,a)d\bv\, da-\int f(t,\xx,\bv,a)\,\partial_th(t,\xx,\bv,a)d\bv\, da.
\end{align*}

Similarly,
\begin{align*}
    &\int h(t,\xx,\bv,a)\,\bv\cdot\gradx f(t,\xx,\bv,a) d\bv\, da\\
    &\quad =\divx\int \bv\,h(t,\xx,\bv,a)f(t,\xx,\bv,a)d\bv\, da-\int f (t,\xx,\bv,a)\,\bv\cdot\gradx h (t,\xx,\bv,a) d\bv\, da.
\end{align*}

Thus, multiplying \eqref{eq:FP} by $h$, integrating over $(\bv,a)$ and applying integration by parts in $(\bv,a)$, whose boundary terms vanish
by Assumption~\ref{ass:regularity}, we transfer the operators of the
right-hand side of \eqref{eq:FP} onto $h$, and obtain
$\partial_t\int hf+\divx\int \bv\,hf=\int(\Aop h)f$, which is
\eqref{eq:weak}.
\end{proof}

\subsection{First-order moments}

\begin{proposition}\label{prop:first_moments}
Under Assumption~\ref{ass:regularity}, the marginal density satisfies
$\partial_t\varrho+\divx(\varrho\av{\uv})=0$. If $\varrho(0,\cdot)$ is uniform,
then $\varrho$ remains uniform if and only if $\divx\av{\uv}=0$. In that
case, for $i=1,2,3$, the mean velocity and the mean scalar satisfy
\begin{align}
\Dt{\av{u^{(i)}}}&=-\frac{1}{\rr}\partial_i\av p+g_i\av\tf-\divx\av{u'^{(i)}\up},\label{eq:mean_u}\\
\Dt{\av\tf}&=-\divx\av{\tf'\up}+\kappa\lapx\av\tf.\label{eq:mean_theta}
\end{align}
\end{proposition}

\begin{proof}
Considering $h(t,\xx,\bv,a)=1$,  we have $\Aop h=0$ and then Eq. \eqref{eq:weak} gives the equation for
$\varrho$. Moreover, when $\varrho$ is uniform  it reduces to $\varrho\,\divx\av{\uv}=0$.
With $h=v^{(i)}$, $\Aop h=b^{(i)}$, and
$\av{b^{(i)}}=-(\rr)^{-1}\partial_i\av p+g_i\av\tf$ because $\av{\up}=0$ and
$\av{\tf'}=0$. Moreover $\av{\uv\,u^{(i)}}=\av{u^{(i)}}\av\uv+\av{u'^{(i)}\up}$, so
that, using $\divx\av\uv=0$,
$\divx\av{\uv\,u^{(i)}}=\av\uv\cdot\gradx\av{u^{(i)}}+\divx\av{u'^{(i)}\up}$,
which yields \eqref{eq:mean_u}. With $h=a$, $\Aop h=b^\tf$; the relaxation
and $c_{4\tf}$ terms have zero mean, so that
$\av{b^\tf}=\kappa\lapx\av\tf$, and the same decomposition yields
\eqref{eq:mean_theta}.
\end{proof}

\begin{remark}\label{rem:RANS}
Equations \eqref{eq:mean_u}--\eqref{eq:mean_theta} coincide with the RANS
equations \eqref{eq:RANS}, except for the mean viscous term
$\nu\lapx\av{u^{(i)}}$, which is absent because \eqref{eq:SDE_u} contains no
corresponding drift, in accordance with the high-Reynolds-number regime
described in Section~\ref{sec:model}. If needed, this term can be
retained by adding $\nu\lapx\av{\uv}(t,X_t)\,dt$ to \eqref{eq:SDE_u}, exactly
as $\kappa\lapx\av\tf$ is included in \eqref{eq:SDE_theta}, without
modifying the second-moment equations of Section~\ref{sec:second}. 

The Reynolds stresses and scalar fluxes in
\eqref{eq:mean_u}--\eqref{eq:mean_theta} are moments of the particle
system, so that the LSM provides a closure of \eqref{eq:RANS}. Their
divergences are part of the exact mean equations implied by the LSM and
cannot be neglected without breaking the consistency between the
particles and the mean fields. 
\end{remark}

From now on, we assume that the initial particle density is uniform and that $\av p$ is chosen so that
$\divx\av\uv=0$; by Proposition~\ref{prop:first_moments}, $\varrho$ then remains uniform at all times, and the
LSM is consistent with the incompressible mean flow of~\eqref{eq:RANS}. Under this assumption, the next section
derives the equations satisfied by the fluctuations along particle trajectories, and the second-moment equations
that the LSM implies.

\section{Fluctuating processes and second-order moments}\label{sec:second}

\subsection{Fluctuations along particle trajectories}

SMCs are transport equations for covariances of fluctuations. To
compare the LSM with them, we first derive the stochastic dynamics of
the fluctuating processes.

\begin{definition}
Let $\Phi(\uv,\tf)$ be a function with mean field $\av\Phi(t,\xx)$. The
fluctuating process associated with $\Phi$ along a particle trajectory
of the LSM is
\begin{equation}
\phi'_t=\Phi(\uv_t,\tf_t)-\av{\Phi}(t,X_t).
\end{equation}
\end{definition}

By \eqref{eq:mean_def}, $\EE[\phi'_t\,|\,X_t=\xx]=0$ for all $(t,\xx)$.

\begin{lemma}\label{lem:fluct}
Let $\phi_t=\Phi(\uv_t,\tf_t)$ and assume $\av\Phi$ is of class $C^1$. Then
\begin{equation}\label{eq:dphi}
d\phi'_t=d\phi_t-\Big(\Dt{\av\Phi}+\up_t\cdot\gradx\av\Phi\Big)(t,X_t)\,dt .
\end{equation}
Conversely, a model for $\phi'_t$ together with an equation for $\av\Phi$
defines a model for $\phi_t=\phi'_t+\av\Phi(t,X_t)$.
\end{lemma}

\begin{proof}
By \eqref{eq:SDE_X}, $t\mapsto X_t$ is of class $C^1$, so the chain rule
applies to $\av\Phi(t,X_t)$ without second-order correction:
$d\av\Phi(t,X_t)=(\partial_t\av\Phi+\uv_t\cdot\gradx\av\Phi)(t,X_t)\,dt$.
Writing $\uv_t=\av{\uv}(t,X_t)+\up_t$ gives \eqref{eq:dphi}.
\end{proof}

\begin{proposition}\label{prop:fluct_sde}
Under Assumption~\ref{ass:regularity}, with $\varrho$ uniform, the
fluctuating processes of the LSM satisfy, for $i=1,2,3$ and with all
fields evaluated at $(t,X_t)$,
\begin{align}
du'^{(i)}_t={}&-\frac{C_R}{2}\frac\pdissip\tke u'^{(i)}_t\,dt-(1-C_2)\,\up_t\cdot\gradx\av{u^{(i)}}\,dt
+(1-C_5)\,g_i\,\tf'_t\,dt\nonumber\\
&+\divx\av{u'^{(i)}\up}\,dt+\sqrt{C_0\pdissip}\,dB^{(i)}_t,\label{eq:du_prime}\\
d\tf'_t={}&-\Big(c_{1\tf}-\frac{C_R}{2}\Big)\frac\pdissip\tke\tf'_t\,dt-(1-c_{4\tf})\,\up_t\cdot\gradx\av\tf\,dt
+\divx\av{\tf'\up}\,dt+\sqrt{c_\tf}\,dW_t.\label{eq:dtheta_prime}
\end{align}
\end{proposition}

\begin{proof}
Apply Lemma~\ref{lem:fluct} with $\Phi=u^{(i)}$ and substitute
\eqref{eq:SDE_u} and \eqref{eq:mean_u}. The mean pressure gradients
cancel; the buoyancy terms combine as
$g_i\tf_t-C_5g_i\tf'_t-g_i\av\tf=(1-C_5)g_i\tf'_t$; the drift
$C_2\,\up_t\cdot\gradx\av{u^{(i)}}$ is added to the term
$-\up_t\cdot\gradx\av{u^{(i)}}$ of \eqref{eq:dphi}; and
$-\bar D\av{u^{(i)}}/\bar Dt$ contributes $+\divx\av{u'^{(i)}\up}$. The same
computation with $\Phi=\tf$, \eqref{eq:SDE_theta} and \eqref{eq:mean_theta}
gives \eqref{eq:dtheta_prime}, the molecular terms $\kappa\lapx\av\tf$
cancelling.
\end{proof}

\begin{remark}[Role of the flux-divergence terms]\label{rem:divergence}
The drifts of \eqref{eq:du_prime}--\eqref{eq:dtheta_prime} contain the
divergences 
\[\divx\av{u'^{(i)}\up}\quad  \text{and}\quad \divx\av{\tf'\up},\]
 which do not
cancel in the derivation. They are necessary for the fluctuation
dynamics to be consistent with $\av{u'^{(i)}}=0$. Indeed, applying
Lemma~\ref{lem:weak} to $h(t,\xx,\bv)=v^{(i)}-\av{u^{(i)}}(t,\xx)$, whose mean
vanishes identically, and using $\av{\uv\,u'^{(i)}}=\av{u'^{(i)}\up}$, gives
$\divx\av{u'^{(i)}\up}=\av{\Aop h}$, where $\Aop h$ evaluated along the
trajectory is the drift of \eqref{eq:du_prime}. All the other terms of
this drift are linear in the fluctuations and have zero conditional
mean, so that the identity holds precisely because of the divergence
term. These terms appear only in the equations of the fluctuations:
the instantaneous dynamics \eqref{eq:SDE} does not contain them.
\end{remark}

\subsubsection*{Moment equations for functions of the fluctuations}

\begin{lemma}\label{lem:second}
Let $Q:\er^3\times\er\to\er$ be a polynomial, and set
$q(t,\xx,\bv,a)=Q\big(\bv-\av{\uv}(t,\xx),\,a-\av\tf(t,\xx)\big)$, so that
$q(t,X_t,\uv_t,\tf_t)=Q(\up_t,\tf'_t)$. Under
Assumption~\ref{ass:regularity}, with $\varrho$ uniform,
\begin{equation}\label{eq:second_identity}
\Dt{\av q}+\divx\av{q\, \up}=\av{\Aop q},
\end{equation}
where $\Aop q(t,X_t,\uv_t,\tf_t)$ is the drift of $Q(\up_t,\tf'_t)$
obtained from Proposition~\ref{prop:fluct_sde} and It\^o's formula.
\end{lemma}

\begin{proof}
Since $Q$ is a polynomial and the mean fields are smooth (Assumption~\ref{ass:regularity}), $q$ is smooth with
polynomial growth in $(\bv,a)$, and Lemma~\ref{lem:weak} applies. With $\varrho$ uniform, \eqref{eq:weak}
reduces to $\partial_t\av q+\divx\av{\uv\,q}=\av{\Aop q}$. Decomposing $\av{\uv\,q}=\av{\uv}\av q+\av{\up\,q}$ and
using $\divx\av\uv=0$, we get $\divx\av{\uv\,q}=\av\uv\cdot\gradx\av q+\divx\av{\up\,q}$, hence~\eqref{eq:second_identity}.

It remains to identify $\Aop q$. On the one hand, It\^o's formula applied to $q(t,X_t,\uv_t,\tf_t)$
along~\eqref{eq:SDE} gives
\[
dq(t,X_t,\uv_t,\tf_t)=\Aop q(t,X_t,\uv_t,\tf_t)\,dt+dM_t,\qquad
dM_t=\sqrt{C_0\pdissip}\,\nabla_\bv q\cdot dB_t+\sqrt{c_\tf}\,\partial_a q\,dW_t ,
\]
with $\Aop$ given by~\eqref{eq:generator}. On the other hand, $q(t,X_t,\uv_t,\tf_t)=Q(\up_t,\tf'_t)$, and It\^o's
formula applied to $Q$ along~\eqref{eq:du_prime}--\eqref{eq:dtheta_prime} gives
\[
dQ(\up_t,\tf'_t)=\Big(\sum_i \beta^{(i)}_t\,\partial_{v_i}Q+\beta^\tf_t\,\partial_aQ
+\frac12C_0\pdissip\,\Delta_\bv Q+\frac12c_\tf\,\partial^2_{aa}Q\Big)(\up_t,\tf'_t)\,dt+d\tilde M_t,
\]
where $\beta^{(i)}_t$ and $\beta^\tf_t$ denote the drifts of~\eqref{eq:du_prime} and~\eqref{eq:dtheta_prime}, and
$d\tilde M_t=\sqrt{C_0\pdissip}\,\nabla_\bv Q\cdot dB_t+\sqrt{c_\tf}\,\partial_aQ\,dW_t$. Since
$\nabla_\bv q=\nabla_\bv Q$ and $\partial_aq=\partial_aQ$ at $(\up_t,\tf'_t)$, the martingale parts coincide, and by
uniqueness of the decomposition of a continuous semimartingale, the drifts coincide as well. Thus  $\Aop q(t,X_t,\uv_t,\tf_t)$
is the drift of $Q(\up_t,\tf'_t)$ given above.
\end{proof}

\begin{remark}
The same equations can be obtained by applying Lemma~\ref{lem:weak}
directly to $h=v^{(i)}v^{(j)}$, $h=a\,v^{(i)}$ and $h=a^2$, and subtracting
the equations satisfied by the products of the corresponding means.
\end{remark}

Lemma~\ref{lem:second} reduces the derivation of any second-moment equation to the computation of the drift
$\Aop q$ for a quadratic $Q$. We apply it below with $Q(\bv,a)=v^{(i)}v^{(j)}$, $v^{(i)}a$ and $a^2$, which yields
the transport equations of the Reynolds stresses $\av{u'^{(i)}u'^{(j)}}$, of the turbulent scalar flux
$\av{u'^{(i)}\tf'}$ and of the scalar variance $\av{\tf'^2}$; each term of these equations is then identified
with its counterpart in a second-moment closure.

\subsection{Reynolds stresses and turbulent kinetic energy}

\begin{proposition}\label{prop:reynolds}
The Reynolds stresses of the LSM satisfy, for $i,j=1,2,3$,
\begin{equation}\label{eq:reynolds}
\Dt{\av{u'^{(i)}u'^{(j)}}}+\divx\av{u'^{(i)}u'^{(j)}\up}
=(1-C_2)\,\mathcal P_{ij}+(1-C_5)\,\mathcal G_{ij}-C_R\frac\pdissip\tke\av{u'^{(i)}u'^{(j)}}+C_0\pdissip\,\delta_{ij}.
\end{equation}
\end{proposition}

\begin{proof}
Take $Q(\up,\tf')=u'^{(i)}u'^{(j)}$ in Lemma~\ref{lem:second}. By It\^o's
 integration by parts formula applied to \eqref{eq:du_prime},
$d(u'^{(i)}u'^{(j)})=u'^{(i)}du'^{(j)}+u'^{(j)}du'^{(i)}+C_0\pdissip\,\delta_{ij}\,dt$, where $\delta_{ij}$ is the Kronecker symbol appearing in the Itô term, while using that the $B^{(i)}$ are independent.  According to Lemma~\ref{lem:second}, we just need to identify the contributions to the drift:  considering the  drift part in \eqref{eq:du_prime}, we also have that  the Rotta terms contribute
$-C_R\frac\pdissip\tke\av{u'^{(i)}u'^{(j)}}$; the mean-gradient terms
contribute
\[
-(1-C_2)\big(\av{u'^{(j)}\up}\cdot\gradx\av{u^{(i)}}+\av{u'^{(i)}\up}\cdot\gradx\av{u^{(j)}}\big)=(1-C_2)\mathcal P_{ij};
\]
the buoyancy terms contribute
$(1-C_5)\big(g_i\av{u'^{(j)}\tf'}+g_j\av{u'^{(i)}\tf'}\big)=(1-C_5)\mathcal G_{ij}$;
and the remaining terms have zero $\av{\cdot}$-mean.
\end{proof}

\begin{corollary}\label{cor:tke}
The turbulent kinetic energy of the LSM satisfies
\begin{equation}\label{eq:tke}
\Dt{\tke}+\frac12\divx\av{|\up|^2\up}
=(1-C_2)\,\mathcal P+(1-C_5)\,\mathcal G-C_R\pdissip+\frac32C_0\pdissip .
\end{equation}
In particular, the energy balance
\[
\Dt{\tke}+\frac12\divx\av{|\up|^2\up}=\mathcal P+\mathcal G-\pdissip
\]
holds if and only if
\begin{equation}\label{eq:C0}
C_0=\frac23\Big(C_R+C_2\frac{\mathcal P}{\pdissip}+C_5\frac{\mathcal G}{\pdissip}-1\Big).
\end{equation}
\end{corollary}

\begin{proof}
Sum \eqref{eq:reynolds} over $i=j=1,2,3$ and divide by $2$, using
$\sum_i\mathcal P_{ii}=2\mathcal P$, $\sum_i\mathcal G_{ii}=2\mathcal G$ and
$\sum_i\av{u'^{(i)}u'^{(i)}}=2\tke$; then solve for $C_0$.
\end{proof}
Note that the positiveness of $C_0$ is realized through the choice of $C_R$ that is discussed in Section~\ref{sec:defined}.

\subsection{Turbulent scalar flux}

\begin{proposition}\label{prop:flux}
The turbulent scalar flux of the LSM satisfies, for $i=1,2,3$,
\begin{equation}\label{eq:flux}
\begin{aligned}
\Dt{\av{u'^{(i)}\tf'}}+\divx\av{u'^{(i)}\tf'\up}
={}&-c_{1\tf}\frac\pdissip\tke\av{u'^{(i)}\tf'}
-(1-C_2)\,\av{\tf'\up}\cdot\gradx\av{u^{(i)}}\\
&-(1-c_{4\tf})\,\av{u'^{(i)}\up}\cdot\gradx\av\tf
+(1-C_5)\,g_i\av{\tf'^2}.
\end{aligned}
\end{equation}
In particular, the vertical flux satisfies
\begin{equation}\label{eq:flux_w}
\begin{aligned}
\Dt{\av{w'\tf'}}+\divx\av{w'\tf'\up}
={}&-c_{1\tf}\frac\pdissip\tke\av{w'\tf'}-(1-C_2)\av{\tf'\up}\cdot\gradx\av w\\
&-(1-c_{4\tf})\av{w'\up}\cdot\gradx\av\tf-(1-C_5)\,g\av{\tf'^2}.
\end{aligned}
\end{equation}
\end{proposition}

\begin{proof}
Take $Q(\up,\tf')=u'^{(i)}\tf'$ in Lemma~\ref{lem:second}; since the
covariation of $u'^{(i)}$ and $\tf'$ vanishes (by independence of $B$ and $W$),
$d(u'^{(i)}\tf')=u'^{(i)}d\tf'+\tf'du'^{(i)}$. By \eqref{eq:dtheta_prime},
$u'^{(i)}d\tf'$ contributes
$-(c_{1\tf}-\frac{C_R}2)\frac\pdissip\tke\av{u'^{(i)}\tf'}-(1-c_{4\tf})\av{u'^{(i)}\up}\cdot\gradx\av\tf$.
By \eqref{eq:du_prime}, $\tf'du'^{(i)}$ contributes
$-\frac{C_R}2\frac\pdissip\tke\av{u'^{(i)}\tf'}-(1-C_2)\av{\tf'\up}\cdot\gradx\av{u^{(i)}}+(1-C_5)g_i\av{\tf'^2}$.
The relaxation rates add up to $c_{1\tf}\pdissip/\tke$. Equation
\eqref{eq:flux_w} is the case $i=3$, with $g_3=-g$.
\end{proof}

\subsection{Scalar variance}

\begin{proposition}\label{prop:variance}
The scalar variance of the LSM satisfies
\begin{equation}\label{eq:variance}
\Dt{\av{\tf'^2}}+\divx\av{\tf'^2\up}
=-2\av{\tf'\up}\cdot\gradx\av\tf-(2c_{1\tf}-C_R)\frac\pdissip\tke\av{\tf'^2}
+2c_{4\tf}\av{\tf'\up}\cdot\gradx\av\tf+c_\tf .
\end{equation}
In particular, for a given $\mathcal R>0$, the relation
\begin{equation}\label{eq:variance_target}
\Dt{\av{\tf'^2}}+\divx\av{\tf'^2\up}=-2\av{\tf'\up}\cdot\gradx\av\tf-\mathcal R\frac\pdissip\tke\av{\tf'^2}
\end{equation}
holds if and only if
\begin{equation}\label{eq:c_theta}
c_\tf=\big(2c_{1\tf}-C_R-\mathcal R\big)\frac\pdissip\tke\av{\tf'^2}-2c_{4\tf}\av{\tf'\up}\cdot\gradx\av\tf .
\end{equation}
\end{proposition}

\begin{proof}
Take $Q(\up,\tf')=\tf'^2$ in Lemma~\ref{lem:second}. By It\^o's formula,
$d(\tf'^2)=2\tf'd\tf'+c_\tf\,dt$, and \eqref{eq:dtheta_prime} gives
\eqref{eq:variance}. Comparing \eqref{eq:variance} with
\eqref{eq:variance_target} yields \eqref{eq:c_theta}.
\end{proof}

According to \cite{Warhaft}, in \eqref{eq:variance_target}, the term $\mathcal R\frac\pdissip\tke\av{\tf'^2}$
models twice the scalar dissipation rate $\pdissip_\tf$, so that $\mathcal R$
is the ratio of the mechanical time scale $\tke/\pdissip$ to the scalar
time scale $\av{\tf'^2}/(2\pdissip_\tf)$. 

\section{Identification with  some second-moment closure model}\label{sec:closure}

The second-moment equations derived in Section~\ref{sec:second} are exact consequences of the LSM: every
unclosed term is expressed through the model coefficients. In this section we compare them with a standard
second-moment closure, in order to identify which closure the LSM reproduces and how its constants relate
to those of the closure. We choose the closure used by \citet{shin2024lagrangian} for the stratified atmospheric
boundary layer, which includes buoyancy effects in all the second-moment equations and is written for potential
temperature, so that the correspondence~\eqref{eq:map_moments} applies. We first recall this closure, then
show that the two systems coincide term by term under explicit relations between the constants, and finally
derive the conditions on these constants under which the LSM is well defined.

\subsection{The second-moment closure of Shin and Baik}

\citet{shin2024lagrangian} developed a Lagrangian stochastic modeling framework for the stratified atmospheric boundary layer.  Their model extends previous Lagrangian formulations to inhomogeneous turbulence through a parameterization of pressure transport and a suitable dissipation model. This approach provides a unified framework for representing turbulent transport and can also be extended to passive scalar dispersion and subgrid-scale mixing processes.

\citet{shin2024lagrangian} model the stratified atmospheric boundary
layer with the SMC of \citet{das-durbin-05}, for the potential
temperature $\Theta$ with reference value $\Thref$ (denoted $\theta_0$
in their paper). Written in the
notation of the present paper, their equations (6)--(8) read, for
$i,j=1,2,3$,
\begin{align}
\Dt{\av{u'^{(i)}u'^{(j)}}}={}&T^t_{ij}+T^p_{ij}
-c_1\frac\pdissip\tke\Big(\av{u'^{(i)}u'^{(j)}}-\frac23\tke\delta_{ij}\Big)
-c_2\Big(\mathcal P_{ij}-\frac23\mathcal P\delta_{ij}\Big)
-c_3\Big(\mathcal D_{ij}-\frac23\mathcal P\delta_{ij}\Big)\nonumber\\
&-c_s\tke\,\mathcal S_{ij}-c_5\Big(\mathcal G^\Theta_{ij}-\frac23\mathcal G^\Theta\delta_{ij}\Big)
+\mathcal P_{ij}+\mathcal G^\Theta_{ij}-\frac23\pdissip\delta_{ij},\label{eq:SB6}\\
\Dt{\av{u'^{(i)}\Theta'}}={}&T^t_{\Theta i}+T^p_{\Theta i}
-c_{1\tf}\frac\pdissip\tke\av{u'^{(i)}\Theta'}
-(1-c_{2\tf})\av{\Theta'\up}\cdot\gradx\av{u^{(i)}}
+c_{3\tf}\av{\Theta'\up}\cdot\partial_i\av{\uv}\nonumber\\
&-(1-c_{4\tf})\av{u'^{(i)}\up}\cdot\gradx\av\Theta
-(1-c_{5\tf})\frac{g_i}{\Thref}\av{\Theta'^2},\label{eq:SB7}\\
\frac12\Dt{\av{\Theta'^2}}={}&T^t_\Theta-\av{\Theta'\up}\cdot\gradx\av\Theta
-\frac{\mathcal R}{2}\frac{\pdissip}{\tke}\av{\Theta'^2}.\label{eq:SB8}
\end{align}
Here $\mathcal P_{ij}$ and $\mathcal P$ are given by \eqref{eq:production},
\[
\mathcal G^\Theta_{ij}=-\frac{1}{\Thref}\big(g_i\av{u'^{(j)}\Theta'}+g_j\av{u'^{(i)}\Theta'}\big),\qquad
\mathcal G^\Theta=\frac12\sum_i\mathcal G^\Theta_{ii},
\]
\[
\mathcal S_{ij}=\frac12\big(\partial_j\av{u^{(i)}}+\partial_i\av{u^{(j)}}\big),\qquad
\mathcal D_{ij}=-\av{u'^{(i)}\up}\cdot\partial_j\av{\uv}-\av{u'^{(j)}\up}\cdot\partial_i\av{\uv},
\]
the turbulent transport terms are defined in \citet[eq.~(3)]{shin2024lagrangian} as
\begin{equation}\label{eq:SB_transport}
T^t_{ij}=-\divx\av{u'^{(i)}u'^{(j)}\up},\qquad
T^t_{\Theta i}=-\divx\av{u'^{(i)}\Theta'\up},
\end{equation}
and $T^p_{ij}$, $T^p_{\Theta i}$ are pressure transport terms. The constants
proposed by \citet{shin2024lagrangian} are reported in
Table~\ref{tab:constants}.

\begin{remark}[Scalar-variance transport]\label{rem:Ttheta}
Below their eq.~(5), \citet{shin2024lagrangian} define
$T^t_\Theta=-\divx\av{\Theta'^2\up}$ and use it in the equation for the half
variance $\frac12\av{\Theta'^2}$. The exact equation for the half variance,
obtained by multiplying the fluctuating part of the scalar equation in
\eqref{eq:boussinesq} by $\Theta'$ and averaging, reads
\[
\frac12\Dt{\av{\Theta'^2}}+\frac12\divx\av{\Theta'^2\up}=-\av{\Theta'\up}\cdot\gradx\av\Theta+\frac{\kappa}{2}\lapx\av{\Theta'^2}-\pdissip_\Theta ,
\]
where $\pdissip_\Theta=\kappa\av{|\gradx\Theta'|^2}$ and the molecular
diffusion term $\frac{\kappa}{2}\lapx\av{\Theta'^2}$ is negligible at high
P\'eclet number. The turbulent transport term consistent with
\eqref{eq:SB8} is therefore
\begin{equation}\label{eq:Ttheta}
T^t_\Theta=-\frac12\divx\av{\Theta'^2\up}.
\end{equation}
We use \eqref{eq:Ttheta} in what follows; it differs by a factor $1/2$
from the literal definition of \citet{shin2024lagrangian}.
\end{remark}

\begin{table}[ht]
\centering
\begin{tabular}{lclc}
\toprule
Constant & Value & Constant & Value\\
\midrule
$c_1$ & 1.8 & $c_{1\tf}$ & 2.5\\
$c_2$ & 0.6 & $c_{2\tf}$ & 0.6\\
$c_3$ & 0.0 & $c_{3\tf}$ & 0.0\\
$c_5$ & 1/3 & $c_{4\tf}$ & 0.0\\
$\mathcal R$ & 1.5 & $c_{5\tf}$ & 1/3\\ 
\bottomrule
\end{tabular}
\caption{Constants of \citet[Table~1]{shin2024lagrangian}. 
 The values of $\mathcal R$ reported by \citet{Warhaft} range from $0.9$ to $2.4$, and tend to about $1.5$ under an imposed uniform mean scalar gradient.
}
\label{tab:constants}
\end{table}

\subsection{Equivalence of the second-moment equations}

\begin{theorem}\label{thm:equivalence}
Let $C_0$ be given by \eqref{eq:C0} and $c_\tf$ by \eqref{eq:c_theta}, and
let the scalar $\tf$ of the LSM be related to the potential temperature
by \eqref{eq:theta_Theta}. Then the second-moment equations
\eqref{eq:reynolds}, \eqref{eq:flux} and \eqref{eq:variance} of the LSM
coincide with the SMC \eqref{eq:SB6}--\eqref{eq:SB8} for the choice of
constants
\begin{equation}\label{eq:identification}
c_1=C_R,\quad c_2=c_{2\tf}=C_2,\quad c_5=c_{5\tf}=C_5,\quad c_3=c_s=c_{3\tf}=0,
\end{equation}
with the same $c_{1\tf}$, $c_{4\tf}$ and $\mathcal R$, with the turbulent
transport terms \eqref{eq:SB_transport} and \eqref{eq:Ttheta}, and
without pressure transport, $T^p_{ij}=T^p_{\Theta i}=0$.
\end{theorem}

\begin{proof}
\emph{Reynolds stresses.} Inserting \eqref{eq:C0} into
\eqref{eq:reynolds} and writing
$C_0\pdissip\delta_{ij}=\frac23\big(C_R\pdissip+C_2\mathcal P+C_5\mathcal G-\pdissip\big)\delta_{ij}$,
the right-hand side of \eqref{eq:reynolds} becomes
\[
-C_R\frac\pdissip\tke\Big(\av{u'^{(i)}u'^{(j)}}-\frac23\tke\delta_{ij}\Big)
-C_2\Big(\mathcal P_{ij}-\frac23\mathcal P\delta_{ij}\Big)
-C_5\Big(\mathcal G_{ij}-\frac23\mathcal G\delta_{ij}\Big)
+\mathcal P_{ij}+\mathcal G_{ij}-\frac23\pdissip\delta_{ij}.
\]
By \eqref{eq:map_moments}, $\mathcal G_{ij}=\mathcal G^\Theta_{ij}$ and
$\mathcal G=\mathcal G^\Theta$. Moving $\divx\av{u'^{(i)}u'^{(j)}\up}$ to the
right-hand side gives \eqref{eq:SB6} with \eqref{eq:identification}.

\emph{Scalar flux.} Multiply \eqref{eq:flux} by $-\Thref$ and use
\eqref{eq:map_moments}: $-\Thref\av{u'^{(i)}\tf'}=\av{u'^{(i)}\Theta'}$,
$-\Thref\av{\tf'\up}=\av{\Theta'\up}$, $\gradx\av\tf=-\Thref^{-1}\gradx\av\Theta$,
and
$-\Thref(1-C_5)g_i\av{\tf'^2}=-(1-C_5)\Thref^{-1}g_i\av{\Theta'^2}$. This is
\eqref{eq:SB7} with $c_{2\tf}=C_2$, $c_{3\tf}=0$, $c_{5\tf}=C_5$ and
$T^t_{\Theta i}$ as in \eqref{eq:SB_transport}.

\emph{Scalar variance.} With \eqref{eq:c_theta}, \eqref{eq:variance}
reduces to \eqref{eq:variance_target}. Multiplying by $\Thref^2/2$ and
using \eqref{eq:map_moments} gives \eqref{eq:SB8} with $T^t_\Theta$ as in
\eqref{eq:Ttheta}.
\end{proof}

\begin{remark}[Relation with the LSM of Shin and Baik]\label{rem:SB_LSM}
\citet[eqs.~(9)--(12)]{shin2024lagrangian} use a simplified form of the
LSM of \citet{das-durbin-05}, which they state to be valid when
$c_{2\tf}=c_2$, $c_{3\tf}=c_3$, $c_{5\tf}=c_5$ and $c_s=0$, and which they
complement with a pressure-transport drift. Their expressions of the
diffusion coefficients and of the realizability bounds (their
eqs.~(12)--(13)) coincide with \eqref{eq:C0}, \eqref{eq:c_theta} and
\eqref{eq:num_constants} below for $c_3=0$. 

The LSM \eqref{eq:SDE}
differs from theirs in three respects: it has no pressure-transport
drift and no $c_3$ term; it is written for the salinity-induced excess
$\tf$; and its velocity equation contains the mean pressure gradient and
the mean buoyancy $\av\tf\vec g$, so that the mean fields
\eqref{eq:mean_u}--\eqref{eq:mean_theta} are computed from the particles,
as in SDM, rather than by a separate host model. 

Theorem~\ref{thm:equivalence} provide a derivation, from the
Fokker--Planck equation, of the correspondence between \eqref{eq:SDE}
and \eqref{eq:SB6}--\eqref{eq:SB8}. The constants of
Table~\ref{tab:constants} satisfy \eqref{eq:identification}, so that the
LSM \eqref{eq:SDE} reproduces this SMC, up to pressure transport, with
$C_R=1.8$, $C_2=0.6$, $C_5=1/3$, $c_{1\tf}=2.5$, $c_{4\tf}=0$ and
$\mathcal R=1.5$.
\end{remark}

\begin{remark}
Two differences with \eqref{eq:SB6}--\eqref{eq:SB8} are intrinsic to the
LSM \eqref{eq:SDE}. First, the turbulent transport terms are moments of
the particle system and are therefore represented without any
gradient-diffusion hypothesis. Second, the pressure transport terms are
absent, since only the mean pressure enters the instantaneous dynamics.
\end{remark}

\paragraph{Salinity and potential temperature.} For the
salinity-induced excess, \eqref{eq:reynolds}, \eqref{eq:flux} and
\eqref{eq:variance} are the SMC \eqref{eq:SB6}--\eqref{eq:SB8} written
for the variable $\tf$, with $\Theta$ replaced by $\tf$, $g_i/\Thref$
replaced by $-g_i$ in \eqref{eq:SB7}, and $\mathcal G^\Theta_{ij}$ replaced
by $\mathcal G_{ij}$ of \eqref{eq:production}. For potential temperature,
Theorem~\ref{thm:equivalence} applies to the particle dynamics
\eqref{eq:SDE_u_Theta}--\eqref{eq:SDE_Theta} of
Remark~\ref{rem:LSM_Theta}, whose second-moment equations are
\eqref{eq:SB6}--\eqref{eq:SB8} directly.

\subsection{Conditions for the LSM to be defined}\label{sec:defined}

The derivations of Sections~\ref{sec:model} and~\ref{sec:second} assume
that the LSM \eqref{eq:SDE} has a solution with the regularity of
Assumption~\ref{ass:regularity}. Existence and uniqueness of solutions
of this conditional McKean--Vlasov system, whose coefficients depend on the
conditional law of $(\uv_t,\tf_t)$ given $X_t$, are not addressed in this
paper. We only point out the following necessary condition and its
consequence.

\paragraph{Non-negativity of the diffusion coefficients.} The diffusion
coefficients of \eqref{eq:SDE} are $\sqrt{C_0\pdissip}$ and $\sqrt{c_\tf}$, so
\eqref{eq:SDE} is defined only if $C_0\geq0$ and $c_\tf\geq0$. With
\eqref{eq:C0} and \eqref{eq:c_theta}, these conditions read
\[
C_R+C_2\frac{\mathcal P}\pdissip+C_5\frac{\mathcal G}\pdissip\geq1,\qquad
2c_{1\tf}\geq C_R+\mathcal R+2c_{4\tf}\frac{\tke}{\pdissip\av{\tf'^2}}\,\av{\tf'\up}\cdot\gradx\av\tf .
\]
They may fail locally, for instance when $\mathcal P+\mathcal G$ is large and
negative. Following \citet{durbin-speziale-94} and
\citet[eq.~(13)]{shin2024lagrangian}, they are enforced by replacing $C_R$
and $c_{1\tf}$, simultaneously in \eqref{eq:SDE}, \eqref{eq:C0} and
\eqref{eq:c_theta}, by the fields
\begin{equation}\label{eq:num_constants}
\begin{aligned}
& C_R^{\mathrm{field}}=\max\Big(C_R,\;1-C_2\frac{\mathcal P}{\pdissip}-C_5\frac{\mathcal G}{\pdissip}\Big),\\
& c_{1\tf}^{\mathrm{field}}=\max\Big(c_{1\tf},
\;\frac12\Big(C_R^{\mathrm{field}}+\mathcal R+2c_{4\tf}\frac{\tke\,\av{\tf'\up}\cdot\gradx\av\tf}{\pdissip\av{\tf'^2}}\Big)\Big).
\end{aligned}
\end{equation}
With these fields, $C_0\geq0$ and $c_\tf\geq0$ hold identically. The
derivations of Sections~\ref{sec:model} and~\ref{sec:second} are
unchanged, since they only use that $C_R$ and $c_{1\tf}$ are evaluated at
$(t,X_t)$, and Theorem~\ref{thm:equivalence} then holds with
$c_1=C_R^{\mathrm{field}}$ and $c_{1\tf}=c_{1\tf}^{\mathrm{field}}$ locally. With the
constants of Table~\ref{tab:constants} and $c_{4\tf}=0$, the second
replacement is active only where $C_R^{\mathrm{field}}>3.5$.

\paragraph{Realizability.} If \eqref{eq:SDE} has a solution, the
second-order moments it produces are moments of a probability measure:
for every $(t,\xx)$, the conditional covariance matrix of
$(\up_t,\tf'_t)$ given $X_t=\xx$ is symmetric positive semidefinite. In
particular $\av{u'^{(i)}u'^{(i)}}\geq0$, $\av{\tf'^2}\geq0$, and the
Cauchy--Schwarz inequalities
$\av{u'^{(i)}u'^{(j)}}^2\leq\av{u'^{(i)}u'^{(i)}}\av{u'^{(j)}u'^{(j)}}$ and
$\av{u'^{(i)}\tf'}^2\leq\av{u'^{(i)}u'^{(i)}}\av{\tf'^2}$ hold. These
\emph{realizability} properties \citep{durbin-speziale-94} are not
guaranteed when the SMC \eqref{eq:SB6}--\eqref{eq:SB8} is solved
directly as a system of partial differential equations; they are
inherited from the LSM only when the conditions $C_0\geq0$ and
$c_\tf\geq0$ hold.

\paragraph{Variants of the LSM.} Setting some of the isotropization
constants to zero yields variants of \eqref{eq:SDE}, summarized in
Table~\ref{tab:hierarchy}. In each variant, $C_0$ is given by
\eqref{eq:C0} with the corresponding constants, $c_\tf$ by
\eqref{eq:c_theta}, and $C_R$, $c_{1\tf}$ are replaced by
\eqref{eq:num_constants}.

\begin{table}[ht]
\centering
\begin{tabular}{lccl}
\toprule
Variant of \eqref{eq:SDE} & $C_2$ & $C_5$ & $C_0$\\
\midrule
Simplified Langevin (no IP) & $0$ & $0$ & $\frac23(C_R-1)$\\[3pt]
IP of shear production (IPU) & $C_2$ or $\ctwovar$ & $0$ & $\frac23\big(C_R+C_2\frac{\mathcal P}{\pdissip}-1\big)$\\[3pt]
IP of buoyancy production (IPO) & $0$ & $C_5$ & $\frac23\big(C_R+C_5\frac{\mathcal G}{\pdissip}-1\big)$\\[3pt]
Full IP (IPUO) & $C_2$ or $\ctwovar$ & $C_5$ & $\frac23\big(C_R+C_2\frac{\mathcal P}{\pdissip}+C_5\frac{\mathcal G}{\pdissip}-1\big)$\\
\bottomrule
\end{tabular}
\caption{Variants of the LSM \eqref{eq:SDE}. When the variable
coefficient $\ctwovar$ is used (see \eqref{eq:ctwovar}), it replaces $C_2$ in \eqref{eq:SDE_u}, in
$C_0$ and in $C_R^{\mathrm{field}}$.}
\label{tab:hierarchy}
\end{table}

\section{Concluding remarks}\label{sec:conclusion}

We have formulated an LSM for saline density currents in the Boussinesq approximation, in which particles carry their velocity and their salinity-induced excess fractional density, and derived from its Fokker--Planck equation the moment equations it implies. The first-order moments satisfy the RANS equations, with Reynolds stresses and scalar fluxes provided by the particles. The fluctuating processes along trajectories obey stochastic differential equations whose drifts contain the divergences of the turbulent fluxes, and the second-order moments obey transport equations that coincide, for the choices \eqref{eq:C0} and \eqref{eq:c_theta} of the diffusion coefficients, with the SMC of \citet{shin2024lagrangian}, with exact turbulent transport and without pressure transport. In particular, the half-variance transport term must carry a factor $1/2$ for this correspondence to hold. Through an affine change of variables, the same results apply to temperature and to potential temperature.

Further work concerns the well-posedness of the conditional McKean--Vlasov system \eqref{eq:SDE}, the closure of the dissipation rate $\pdissip$, the calibration of the constants for saline currents, and the numerical validation of the particle method \citep[see][for its implementation in atmospheric flows]{BoDuDrViBr-18} on laboratory density currents \citep{Perez-Diaz_all_2018,Perez-Diaz_all_2019}, for which the boundary conditions of Appendix~\ref{app:wall} are required.

\subsubsection*{Acknowledgment}
All the authors acknowledge the support of Inria Associate Team program and are involved in the SWAM EA\_Team\footnote{see also \href{https://project.inria.fr/swam/}{project.inria.fr/swam/} }. 
\newline K.M. acknowledges the support of ANID FONDECYT/POSTDOCTORADO N${}^\circ$ 3210111 and the Centro de Modelamiento Matemático (CMM) BASAL fund FB210005 for Center of Excellence from ANID-Chile.
\newline This work was also partially supported by the REGIONAL PROGRAMME MATH-AMSUD CH$A^2$MAN 2024 (grant CH:AMSUD24005 / BR:AMSUD3169225P /  FR:AMSUD54247VM), the ECOS-Sud bilateral cooperation program  under project No. C25E10 (entitled “Transport by complex flows”). The authors thank  MEAE-France,  MESR-France, and ANID-Chile for their financial and institutional support.

\subsubsection*{Declaration of generative AI use}
During the preparation of this work, the authors used AI to improve the clarity and structure of the text, and to check some calculations. All AI suggestions were reviewed, verified and edited by the authors, who take full responsibility for the content of the publication.

\appendix
\section{Wall boundary conditions for velocity and scalar}\label{app:wall}

Near a solid bottom, the high-Reynolds-number assumption of Section~\ref{sec:model} fails: in a thin layer adjacent to the wall, molecular viscosity controls the flow. Following the wall-function approach \citep[Ch.~7]{Pope_2000}, this layer is not resolved by the LSM. Its effect is represented by a reflection condition on the particles, combined with wall values of the covariances deduced from the logarithmic law of the wall. We state these conditions for a horizontal bottom $z=0$. For an inclined bottom, the same relations hold in the local frame attached to the wall, $w$ being then the velocity component along the wall normal.

\paragraph{Friction velocity and roughness.} The flow exerts on the bottom a tangential force per unit area, the \emph{wall shear stress} $\vec\tau_w$ (in Pa). Close to the wall, but outside the viscous sublayer, viscous stresses are negligible, and the turbulent momentum flux $-\rr\big(\av{u'w'},\av{v'w'}\big)$ is approximately uniform in $z$ and equal to $\vec\tau_w$. The \emph{friction velocity}
\begin{equation}\label{eq:ustar}
\ustar=\Big(\frac{|\vec\tau_w|}{\rr}\Big)^{1/2}
=\big(\av{u'w'}^2+\av{v'w'}^2\big)^{1/4}
\end{equation}
is the velocity scale of the near-wall turbulence, and $\nu/\ustar$ is
the corresponding viscous length scale. Distances expressed in this unit
are denoted with a superscript $+$, as in $z^+=z\ustar/\nu$.

The bottom is characterized by its \emph{roughness height} $k_s$, the
height of the sand grains that would produce the same resistance as the
actual asperities of the bottom (equivalent sand-grain roughness). Its
dynamical effect depends on $k_s^+=k_s\ustar/\nu$. The wall is
\emph{hydraulically smooth} if $k_s^+\lesssim5$, the asperities then
lying inside the viscous sublayer, and \emph{fully rough} if
$k_s^+\gtrsim70$. Between these two bounds, the regime is transitional.

\paragraph{Logarithmic law of the wall.}
In the logarithmic layer, $z^+\gtrsim30$ and $z$ small compared with the
depth of the current, the magnitude of the mean horizontal velocity
$U(z)=\big(\av u^2+\av v^2\big)^{1/2}$ satisfies
\begin{equation}\label{eq:loglaw}
U(z)=\frac{\ustar}{\kappa_{\mathrm{vK}}}\log\frac{z}{z_0},
\end{equation}
where $\kappa_{\mathrm{vK}}\simeq0.41$ is the von K\'arm\'an constant
and $z_0$ the \emph{roughness length}. For a fully rough wall,
$z_0=k_s/30$. For a smooth wall,
$z_0=\frac{\nu}{\ustar}e^{-\kappa_{\mathrm{vK}}B}\simeq\nu/(9\ustar)$,
with $B\simeq5.2$ \citep[Ch.~7]{Pope_2000}. 

LSM methods are most often associated with  average fields  estimated on a  resolution mesh. Let $z_c$ be the height of the centers of the cells adjacent to the bottom, assumed to lie in the logarithmic layer. Evaluating \eqref{eq:loglaw} at $z_c$ gives, in each
bottom cell,
\begin{equation}\label{eq:ustar_log}
\ustar=\frac{\kappa_{\mathrm{vK}}\,U(z_c)}{\log(z_c/z_0)}.
\end{equation}
For a smooth wall, $z_0$ depends on $\ustar$, and
\eqref{eq:ustar_log} is solved by fixed-point iteration. The law
\eqref{eq:loglaw} holds for a neutrally stratified wall layer;
buoyancy corrections of Monin--Obukhov type are neglected here.

\paragraph{Wall covariances.}
The covariances between the vertical velocity and the other
components of the particle state are prescribed at the bottom. In each
bottom cell, with horizontal position $(x,y)$,
\begin{align}
\av{u'w'}(t,x,y)&=-\bigg(\frac{\av u}{\sqrt{\av u^2+\av v^2}}\,\ustar^2\bigg)(t,x,y),
\label{eq:MESO-NH:uw}\\
\av{v'w'}(t,x,y)&=-\bigg(\frac{\av v}{\sqrt{\av u^2+\av v^2}}\,\ustar^2\bigg)(t,x,y),
\label{eq:MESO-NH:vw}\\
\av{\tf'w'}(t,x,y)&=Q_\star(t,x,y).
\label{eq:MESO-NH:tw}
\end{align}
The first two relations express that the wall shear stress is aligned
with the near-wall mean velocity and opposed to it, its magnitude
being $\rr\ustar^2$, consistently with \eqref{eq:ustar}. In
\eqref{eq:MESO-NH:tw}, $Q_\star$ is the flux of $\tf$ through the
bottom, whose value depends on the nature of the scalar.
\begin{itemize}
\item \emph{Salt over an impermeable bottom.} No salt enters or leaves
  the domain through the bottom, so that $Q_\star=0$. A non-zero value
  would require a source of salt at the bed, such as dissolution or   injection.
\item \emph{Temperature or potential temperature with a prescribed
  surface heat flux.} If a sensible heat flux $H$ (in W\,m$^{-2}$,
  positive upward) is imposed at the bottom, then
  $\av{w'\Theta'}=H/(\rr c_p)$, where $c_p$ is the specific heat at
  constant pressure, and \eqref{eq:map_moments} gives
  $Q_\star=-H/(\rr c_p\Thref)$.
\item \emph{Prescribed bottom value of the scalar.} If the value $\tf_s$ at the bottom is given, $Q_\star$ is deduced from Monin--Obukhov similarity, see~\eqref{eq:MO_fluxes} in Remark~\ref{rem:MO}.
\end{itemize}

\paragraph{Reflection of the fluid particles.}
Particles are reflected on the horizontal plane
$z=z_{\mathrm{mirror}}$, with $z_0<z_{\mathrm{mirror}}<z_c$. When a
particle crosses this plane during a time step, its vertical position
is reflected, $X^{(3)}\mapsto2z_{\mathrm{mirror}}-X^{(3)}$. Its
vertical velocity is reversed, and its other components are corrected
according to their covariance with $w'$:
\begin{equation}\label{eq:reflection}
w_{\mathrm{in}}=-w_{\mathrm{out}},\qquad
\phi_{\mathrm{in}}=\phi_{\mathrm{out}}
-2\frac{\av{\phi'w'}}{\av{w'^2}}\,w_{\mathrm{out}},
\quad\phi\in\{u,v,\tf\},
\end{equation}
where the covariances $\av{\phi'w'}$ take the prescribed wall values
(\ref{eq:MESO-NH:uw}, \ref{eq:MESO-NH:vw}, \ref{eq:MESO-NH:tw}). Since the bottom is impermeable, $\av w=0$ there,
so that $w=w'$. Writing $\phi'=a_\phi w'+r_\phi$, with
$a_\phi=\av{\phi'w'}/\av{w'^2}$ and $r_\phi$ uncorrelated with $w'$,
\eqref{eq:reflection} reverses $w'$ and the part $a_\phi w'$ of $\phi'$
correlated with it, and leaves $r_\phi$ unchanged. This rule imposes
the prescribed fluxes at the wall. Indeed, each crossing particle
contributes $w_{\mathrm{out}}\phi_{\mathrm{out}}
+w_{\mathrm{in}}\phi_{\mathrm{in}}=2a_\phi w_{\mathrm{out}}^2$ to the
flux of $\phi$ through the plane. When the distribution of $w$ at the
plane is symmetric, the outgoing particles carry half of $\av{w'^2}$,
and the resulting flux is $a_\phi\av{w'^2}=\av{\phi'w'}$. In
particular, the scalar of a particle is unchanged by the reflection,
and the momentum flux to the bottom is $\rr\ustar^2$.

\begin{remark}[Stratified wall layer]\label{rem:MO}
The law \eqref{eq:loglaw} holds for a neutrally stratified wall layer.
When buoyancy acts in the wall layer, it is replaced by the
Monin--Obukhov similarity laws
\citep{monin-obukhov-54,businger-etal-71,dyer74}. The stratification of
the wall layer is measured by the ratio $z/L$, where the
\emph{Monin--Obukhov length} is
\begin{equation}\label{eq:MO_length}
L=\frac{\ustar^3}{\kappa_{\mathrm{vK}}\,g\,Q_\star},
\end{equation}
and $Q_\star=\av{\tf'w'}$ is the bottom flux of
\eqref{eq:MESO-NH:tw}. Since $-gQ_\star$ is the buoyancy production
$\mathcal G$ at the wall, $L>0$ for a stable wall layer and $L<0$ for
an unstable one, and $|L|$ is the height above which buoyancy
dominates shear production. For potential temperature,
\eqref{eq:map_moments} gives
$L=-\ustar^3\Thref/(\kappa_{\mathrm{vK}}\,g\,\av{w'\Theta'})$, the
usual atmospheric definition.

The mean velocity and the mean scalar in the wall layer then satisfy
\begin{equation}\label{eq:MO_profiles}
U(z)=\frac{\ustar}{\kappa_{\mathrm{vK}}}\Big(\log\frac{z}{z_0}-\Psi_M\Big(\frac zL\Big)\Big),\qquad
\av\tf(z)-\tf_s=-\frac{Q_\star}{\kappa_{\mathrm{vK}}\ustar}\Big(\log\frac{z}{z_{0\tf}}-\Psi_H\Big(\frac zL\Big)\Big),
\end{equation}
where $\tf_s$ is the value of the scalar at the bottom, $z_{0\tf}$ the
roughness length for the scalar, and $\Psi_M$, $\Psi_H$ are stability
functions with $\Psi_M(0)=\Psi_H(0)=0$. Commonly used forms are, for
$\zeta=z/L\geq0$ (stable),
\[
\Psi_M(\zeta)=\Psi_H(\zeta)=-5\,\zeta ,
\]
valid for $\zeta\lesssim1$ \citep{businger-etal-71,dyer74}, see
\citet{beljaars-holtslag-91} for very stable conditions, and, for
$\zeta<0$ (unstable), with $x=(1-16\,\zeta)^{1/4}$
\citep{paulson70},
\[
\Psi_M(\zeta)=2\log\frac{1+x}{2}+\log\frac{1+x^2}{2}-2\arctan x+\frac\pi2,\qquad
\Psi_H(\zeta)=2\log\frac{1+x^2}{2}.
\]

Evaluated at $z_c$, \eqref{eq:MO_profiles} replaces \eqref{eq:ustar_log}
by
\begin{equation}\label{eq:MO_fluxes}
\ustar=\frac{\kappa_{\mathrm{vK}}\,U(z_c)}{\log(z_c/z_0)-\Psi_M(z_c/L)},\qquad
Q_\star=-\frac{\kappa_{\mathrm{vK}}\,\ustar\,\big(\av\tf(z_c)-\tf_s\big)}{\log(z_c/z_{0\tf})-\Psi_H(z_c/L)}.
\end{equation}
\end{remark}

\end{document}